\documentclass[%
reprint,
superscriptaddress,
 amsmath,amssymb,
 aps,
pra,
]{revtex4-2}

\usepackage{url}
\usepackage{graphicx}

\usepackage{bm}

\usepackage[english]{babel}

\usepackage{natbib}

\usepackage{datetime2}

\usepackage{letltxmacro}

\LetLtxMacro{\ORIGselectlanguage}{\selectlanguage}
\makeatletter
\DeclareRobustCommand{\selectlanguage}[1]{%
  \@ifundefined{alias@\string#1}
    {\ORIGselectlanguage{#1}}
    {\begingroup\edef\x{\endgroup
       \noexpand\ORIGselectlanguage{\@nameuse{alias@#1}}}\x}%
}
\newcommand{\definelanguagealias}[2]{%
  \@namedef{alias@#1}{#2}%
}
\makeatother

\definelanguagealias{en}{english}

\usepackage{amssymb}

\usepackage{comment}

\usepackage{xcolor}

\usepackage[hidelinks]{hyperref}


\begin{document}

\title{Heat-Driven Voltage Amplification in a Superconducting Tunnel Junction}
\author{G. Trupiano} 
\email[Corresponding author: ]{giacomo.trupiano@sns.it}
\affiliation{Istituto Nanoscienze-CNR, NEST-SNS, Piazza San Silvestro 12, 56127 Pisa, Italy}

\author{F. Antola}
\affiliation{Istituto Nanoscienze-CNR, NEST-SNS, Piazza San Silvestro 12, 56127 Pisa, Italy}

\author{G. De Simoni}
\affiliation{Istituto Nanoscienze-CNR, NEST-SNS, Piazza San Silvestro 12, 56127 Pisa, Italy}

\author{F. Giazotto}
\affiliation{Istituto Nanoscienze-CNR, NEST-SNS, Piazza San Silvestro 12, 56127 Pisa, Italy}

\begin{abstract}
Amplifying weak electrical signals near millikelvin devices is limited by the cooling power available at these temperatures. We demonstrate quasi-static thermoelectric voltage amplification using an asymmetric aluminum-based superconducting tunnel junction at a bath temperature of $25\,\mathrm{mK}$. Heating the electrode with the larger superconducting gap drives a quasiparticle current against the junction voltage, enabling the junction to deliver DC electrical power. At an estimated heating power of $100\,\mathrm{pW}$ applied to this electrode, the measured DC current–voltage characteristic exhibits a region of negative differential resistance that enables voltage amplification with a series load. Changing the load at $25\,\mathrm{mK}$, we obtain voltage gains that exceed $10\,\mathrm{dB}$ for an input with a maximum amplitude of $1\,\mu\mathrm{V}$. Amplification is also observed at bath temperatures up to $200\,\mathrm{mK}$. These results establish bipolar superconducting thermoelectricity as a mechanism for direct voltage-to-voltage amplification at mixing-chamber temperatures.
\end{abstract}

\maketitle

\section{Introduction}

Low-amplitude electrical signals from devices operated at millikelvin temperatures are often routed from the mixing chamber of a dilution refrigerator to amplifiers at higher-temperature stages. Parasitic capacitance and impedance along the interconnects can attenuate these signals and limit the readout bandwidth. Placing the amplifier closer to the device would shorten the interconnect but requires an active element whose power dissipation does not exceed the available cooling capacity of the mixing chamber~\cite{curry2019single}.

\begin{figure*}[t]
\centering
\includegraphics[width=\linewidth]{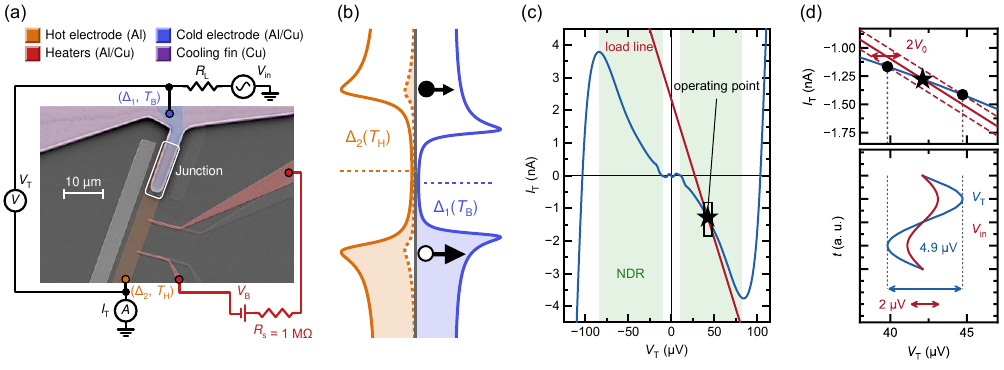}
\caption{Device and amplification principle.
(a) False-color scanning electron micrograph and measurement circuit. The hot Al electrode has the larger gap $\Delta_2$, while the cold Cu/Al bilayer has the smaller gap $\Delta_1$. Red marks the heaters and purple the Cu cooling fin, which acts as a quasiparticle trap. The scale bar is $10\,\mu\mathrm{m}$. The circuit indicates the electrical input $V_{\mathrm{in}}$, load $R_L$, junction voltage $V_T$, current $I_T$, and heater-bias voltage $V_B$ applied through a resistor $R_s=1\,\mathrm{M\Omega}$.
(b) Density of states (DoS) and thermal occupations: voltage shifts the relative spectra and changes the quasiparticle tunneling balance. Each ideal electrode spectrum is particle--hole symmetric. Here, $T_H$ denotes the hot-electrode temperature and $T_B$ the bath-temperature reference.
(c) Smoothed measured DC characteristic at a bath temperature of $25\,\mathrm{mK}$, with estimated hot-electrode heating power $P_H\simeq68\,\mathrm{pW}$. Shading marks the NDR regions,  while the load line, operating point (star) and zoom window are indicated. 
(d) Load-line construction (top) and corresponding calculated finite-amplitude voltage waveforms (bottom), obtained from the measured DC characteristic. A peak-to-peak input of $2V_0=2\,\mu\mathrm{V}$ gives a calculated peak-to-peak output of $4.90\,\mu\mathrm{V}$ for $R_L=11\,\mathrm{k\Omega}$ and $R_{L,\mathrm{eff}}=11.70\,\mathrm{k\Omega}$.}
\label{fig:device}
\end{figure*}

Differential DC-coupled cryogenic semiconductor amplifiers preserve DC and slowly varying signal components~\cite{beev2013fully}, with megahertz bandwidths demonstrated at $4\,\mathrm{K}$~\cite{zavjalov2019cryogenic}. Low-noise SiGe amplifiers have been developed for radio-frequency operation~\cite{ivanov2011cryogenic}, and transistor amplifiers have been operated at the mixing-chamber stage for charge-sensor readout~\cite{curry2019single}. Low-power high-electron-mobility transistor (HEMT) amplifiers provide a complementary approach for subkelvin operation~\cite{korolev2014extra}, and HEMT-based transimpedance stages enable rapid current measurements at cryogenic temperatures~\cite{bohuslavskyi2022fast}.
Superconducting devices provide distinct amplification mechanisms. Superconducting quantum interference devices (SQUIDs) convert inductively coupled magnetic flux into a voltage response~\cite{clarke2004squid}, whereas Josephson parametric amplifiers transfer energy from a pump to a microwave signal via a nonlinear superconducting inductance~\cite{castellanosbeltran2007widely,macklin2015near}. Despite these advances, direct voltage-to-voltage amplification of slowly varying signals at mixing-chamber temperatures remains largely unexplored in superconducting electronics. Thermally controlled quasiparticle transport offers an alternative mechanism for electrical amplification~\cite{trupiano2026thermally}. In this approach, the strong energy dependence of the superconducting quasiparticle density of states makes the tunneling current sensitive to both quasiparticle energy and occupation~\cite{giazotto2006opportunities}.

Nevertheless, in the linear-response regime, particle--hole symmetry ensures that the electron-like and hole-like contributions to the thermally induced charge current cancel. A finite charge thermoelectric response can be obtained by combining spin-split superconducting spectra with spin-selective tunneling~\cite{ozaeta2014predicted,kolenda2016observation}. Nonlinear bipolar thermoelectricity provides an alternative mechanism: under a sufficiently large temperature bias, a superconducting junction with unequal electrode gaps can deliver electrical power at a nonzero voltage even when the quasiparticle spectrum of each electrode remains particle--hole symmetric~\cite{marchegiani2020nonlinear}.

The bipolar response requires a temperature bias in which the electrode with the larger superconducting gap is hotter than the electrode with the smaller gap, as well as a voltage bias that shifts their quasiparticle spectra relative to one another. Thermal excitation increases the occupation of quasiparticle states above the larger gap. At appropriate nonzero voltages, these states align with the rapidly decreasing quasiparticle density of states above the gap edge of the colder electrode, favoring tunneling that drives a current opposite to the applied bias. Reversing the voltage selects the particle--hole-conjugate tunneling process and reverses the current, thereby enabling electrical power generation at either bias polarity~\cite{marchegiani2020superconducting, antola2026bipolar}.

Superconducting thermoelectric engines have been shown to convert a thermal bias into electrical power and to permit phase control of this conversion. Recent experiments have extended demonstrations of bipolar thermoelectricity to multistable superconducting circuits~\cite{germanese2022bipolar,germanese2023phase,antola2026automata}.

However, for amplification, power generation and negative differential conductance must be distinguished. Power generation requires the current to oppose the voltage, whereas negative differential conductance only requires the current to decrease as the voltage increases, a local slope condition already established in superconducting quasiparticle tunneling~\cite{giaever1961study}. A well-established semiconductor example is the resonant-tunneling diode, where bias-dependent transmission through a quantum well produces negative differential resistance~\cite{sollner1983resonant}. This property has been exploited to realize microwave amplifiers based on resonant-tunneling diodes~\cite{lee2014reflection,wagih2026resonant}. In this circuit, a series load converts negative differential resistance into voltage gain. As the junction voltage increases, the current decreases, reducing the load-voltage drop and amplifying the voltage excursion across the junction. This load-controlled amplification mechanism was theoretically proposed, including ideal operation without DC junction bias~\cite{trupiano2026zero}.

We employ this mechanism in an asymmetric Al/AlO$_x$/Cu–Al tunnel junction by heating the electrode with the larger superconducting gap. At a bath temperature of $25\,\mathrm{mK}$ and a small but nonzero junction bias, we measure a quasi-static voltage gain that exceeds $10\,\mathrm{dB}$ and show that the external load controls the gain. To our knowledge, this is the first experimental demonstration of voltage amplification driven by bipolar superconducting thermoelectricity, establishing its viability for direct voltage-to-voltage amplification at mixing-chamber temperatures.

\section{Results and Discussion}

The principal device, Device A, is an asymmetric Al/AlO$_x$/Cu--Al tunnel junction shown in Fig.~\ref{fig:device}(a), fabricated using standard shadow-evaporation and oxidation techniques employed in Al/AlO$_x$/Al superconducting circuits (see Appendix~\ref{sec:fabrication} for fabrication details). The Al electrode has the larger superconducting gap $\Delta_2$, while proximity coupling in the colder Cu/Al bilayer produces the smaller effective gap $\Delta_1$. The junction has an overlap area of approximately $50\,\mu\mathrm{m}^2$ and an estimated normal-state tunnel resistance $R_T\simeq57\,\Omega$. Cu faces the tunnel barrier, so tunneling probes the proximity-induced quasiparticle spectrum on the Cu side, realizing an S/I/NS configuration~\cite{hijano2023bipolar}. Two auxiliary tunnel junctions heat the Al electrode independently of the electrical input, while a Cu quasiparticle trap coupled to the cold bilayer promotes quasiparticle evacuation and thermal anchoring~\cite{antola2026automata}. 

\begin{figure}[t]
\centering
\includegraphics[width=.97\columnwidth]{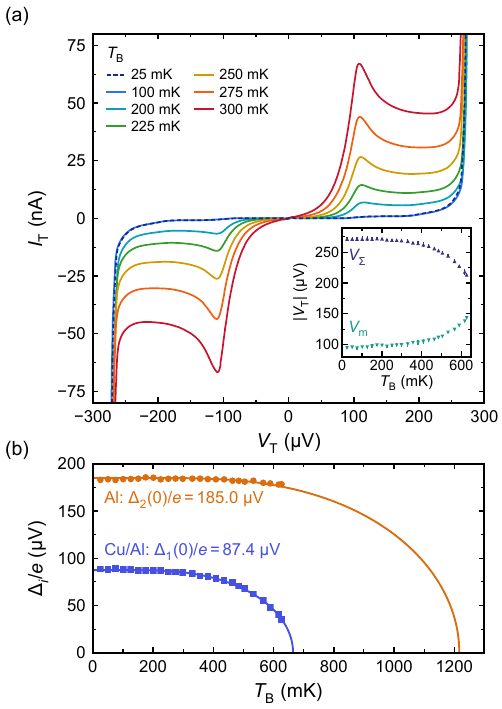}
\caption{Equilibrium tunneling spectra and superconducting gaps of Device A without heater drive.
(a) Selected current--voltage characteristics at the bath temperatures indicated in the legend. The inset shows the extracted sum-gap ($V_\Sigma$) and matching-peak ($V_\mathrm{m}$) voltages as functions of bath temperature. Error bars indicate position-extraction scatter and are mostly smaller than the symbols.
(b) Correlated gap reconstructions for the Cu/Al bilayer and Al. Solid curves show the BCS fit for the bilayer and for Al. Details are given in Appendix~\ref{sec:spectra}.}
\label{fig:spectroscopy}
\end{figure}

Figure~\ref{fig:device}(b) illustrates the quasiparticle densities of states and thermal occupations. The corresponding quasiparticle tunneling current is given by Eq.~\eqref{eq:tunnel-current} in Appendix~\ref{sec:spectra}. The pronounced peaks at the superconducting gap edges make tunneling sensitive to their relative alignment, controlled by the junction voltage, and to the quasiparticle occupations, modified by heating. The same spectral structure produces characteristic features in the equilibrium tunneling response: a sum-gap threshold at $e|V_\Sigma|\simeq\Delta_1+\Delta_2$ and a matching peak at $e|V_\mathrm{m}|\simeq|\Delta_2-\Delta_1|$, where the gap-edge peaks of the two densities of states align. The matching-peak current increases with temperature, as more quasiparticle states at the gap edges become occupied. The voltages associated with these features, extracted from the equilibrium tunneling characteristics, are shown in the inset of Fig.~\ref{fig:spectroscopy}(a) and used to reconstruct the superconducting gaps. The fits to their temperature dependence in Fig.~\ref{fig:spectroscopy}(b) give zero-temperature values of approximately $87\,\mu\mathrm{eV}$ for the bilayer and $185\,\mu\mathrm{eV}$ for Al. Their ratio, approximately $0.47$, is close to the value of $0.5$ assumed in the theoretical proposal~\cite{trupiano2026zero} and within the range identified for optimal bipolar thermoelectric performance~\cite{germanese2022bipolar}.

To suppress the Josephson current and access quasiparticle transport, we applied an in-plane magnetic field (see Appendix~\ref{sec:setup} for details of the experimental setup). Figure~\ref{fig:device}(c) shows a representative DC characteristic under thermal driving at a bath temperature of $25\,\mathrm{mK}$. The shaded regions exhibit negative differential resistance (NDR): the current decreases as the junction voltage increases ($\mathrm{d}I_T/\mathrm{d}V_T<0$). This negative differential response enables voltage amplification through the series load. At the selected operating point, the junction also exhibits \textit{absolute negative conductance}: the thermoelectric current flows against the applied junction voltage, so that $I_TV_T<0$. The junction therefore delivers DC electrical power, converting part of the energy supplied by the thermal imbalance into electrical work. Near zero voltage, the heated characteristic shows currents on the order of $0.2\,\mathrm{nA}$, but without a discernible vertical Josephson-like branch. In all amplification measurements on both devices, the residual current near zero voltage remains well below $1\,\mathrm{nA}$, compared to a maximum critical current of approximately $3.4\,\mu\mathrm{A}$ in separate current-ramp measurements at $25\,\mathrm{mK}$. The microscopic origin of the near-zero voltage characteristic remains unresolved, and the useful experimental operating points lie at a small nonzero bias rather than at the ideal zero-bias point of the theoretical proposal~\cite{trupiano2026zero}.

For the characteristic in Fig.~\ref{fig:device}(c), the estimated power delivered to the Al electrode is approximately $68\,\mathrm{pW}$. This is half of the power $I_HV_H\simeq137\,\mathrm{pW}$ dissipated in the two series heaters, assuming equal power partition between the electrodes of each heater junction, with $I_H\simeq V_B/R_s\simeq125\,\mathrm{nA}$ fixed by the bias resistor (Appendix~\ref{sec:heater-method}). The heater-dependent characteristics reported in Appendix~\ref{sec:heater-method} (Fig.~\ref{fig:heater-dependence}) show that the thermoelectric branch remains relatively stable over a range of heating powers before weakening under stronger thermal driving. This behavior is consistent with effective thermal anchoring of the cold electrode, aided by the Cu quasiparticle trap.

\begin{figure}[t]
\centering
\includegraphics[width=.97\columnwidth]{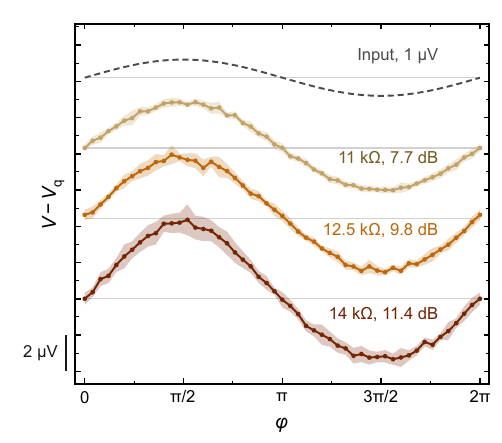}
\caption{Quasi-static voltage amplification at three selected loads. Colored traces show current-reconstructed, phase-folded junction-voltage modulations about their quiescent voltages $V_q$, and the dashed trace the nominal sinusoidal input. Traces are vertically offset for clarity, with individual zero-modulation reference lines. The voltage scale bar is $2\,\mu\mathrm{V}$. The bath temperature is $25\,\mathrm{mK}$ and the input is $1\,\mu\mathrm{V}$ peak. For $R_L=11$, $12.5$, and $14\,\mathrm{k}\Omega$, the respective gains are $7.7\pm0.4$, $9.8\pm0.4$, and $11.4\pm0.8\,\mathrm{dB}$, and $L_{\mathrm{THD}}$ is $33$, $30$, and $23\,\mathrm{dB}$, respectively. Shading and gain uncertainties show standard deviations over ten cycles.}
\label{fig:amplification}
\end{figure}

The series load converts the NDR response into voltage gain. In Fig.~\ref{fig:device}(a), the input $V_{\mathrm{in}}$ is applied across the load and junction, and the output is the junction voltage $V_T$. The intersection of the junction characteristic and the load line selects the operating point. Modulating the input shifts the load line, thus moving this intersection along the NDR branch. Figure~\ref{fig:device}(d) illustrates the resulting amplified excursions, constructed from the measured DC characteristic.  For the $11\,\mathrm{k}\Omega$ operating point of Fig.~\ref{fig:amplification}, this construction gives $7.8\,\mathrm{dB}$, consistent with the measured $7.7\,\mathrm{dB}$. For small excursions around an operating point with differential resistance $r_d=(\mathrm{d}I_T/\mathrm{d}V_T)^{-1}<0$, this voltage redistribution gives the differential gain $g_V=\mathrm{d}V_T/\mathrm{d}V_{\mathrm{in}}$:
\begin{equation}
g_V=\frac{r_d}{r_d+R_{L,\mathrm{eff}}}
   =\frac{1}{1-R_{L,\mathrm{eff}}/|r_d|},
\label{eq:results-circuit-gain}
\end{equation}
where $R_{L,\mathrm{eff}}=R_L+R_{\mathrm{series}}$ includes the external load and the combined resistance of the filters on both electrical leads to the junction and the connecting cables, $R_{\mathrm{series}}=0.70\,\mathrm{k}\Omega$. In the quasistatic resistive-circuit model, local stability requires $0<R_{L,\mathrm{eff}}<|r_d|$. Within this domain, the gain is positive and greater than unity, increasing as the effective load approaches $|r_d|$. However, local stability does not guarantee a unique load-line intersection. Although competing stable solutions enable thermoelectric memory and switching devices~\cite{antola2026automata}, robust analog amplification favors a unique stable operating point throughout the input excursion.

Figure~\ref{fig:amplification} demonstrates load-controlled voltage amplification at $25\,\mathrm{mK}$. With a fixed input at $1\,\mu\mathrm{V}$ (peak), increasing $R_L$ from $11$ to $12.5$ and $14\,\mathrm{k}\Omega$ increases the finite-amplitude gain from $7.7$ to $9.8$ and $11.4\,\mathrm{dB}$, respectively. The three responses are obtained near the same finite-bias operating point, with $V_q\simeq42\,\mu\mathrm{V}$ and $|r_d|\simeq19.2\,\mathrm{k}\Omega$. As the gain and output excursion grow, the $14\,\mathrm{k}\Omega$ waveform in Fig.~\ref{fig:amplification} departs more visibly from a sinusoid.

\begin{figure}[t]
\centering
\includegraphics[width=.97\columnwidth]{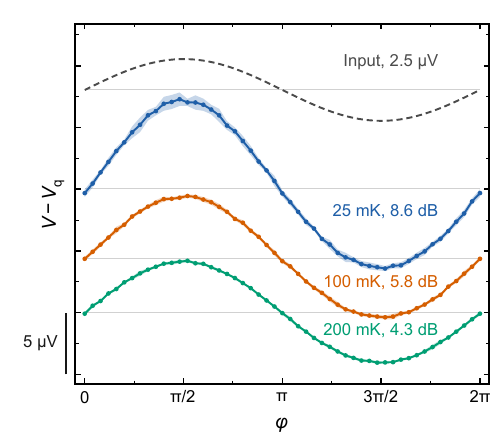}
\caption{Voltage amplification at selected bath temperatures in Device A. Colored traces show current-reconstructed, phase-folded junction-voltage modulations about $V_q$, with markers at sampled phases. The dashed trace shows the common nominal $2.5\,\mu\mathrm{V}$ peak input. Traces are vertically offset for clarity, with individual zero-modulation reference lines. The voltage scale bar is $5\,\mu\mathrm{V}$ and shading shows one standard deviation over ten cycles. The loads at $25$, $100$, and $200\,\mathrm{mK}$ are $12.5$, $10$, and $13\,\mathrm{k}\Omega$, respectively, with $R_{\mathrm{series}}=0.70\,\mathrm{k}\Omega$.}
\label{fig:temperature-waveforms}
\end{figure}

Figure~\ref{fig:temperature-waveforms} shows that amplification persists up to $200\,\mathrm{mK}$, with gains of about $4$ to $9\,\mathrm{dB}$ for a common nominal peak input of $2.5\,\mu\mathrm{V}$ and comparable estimated hot-electrode heating powers of approximately $70\,\mathrm{pW}$. Therefore, amplification is not restricted to a single bath temperature or operating point.

\begin{figure}[t]
\centering
\includegraphics[width=.97\columnwidth]{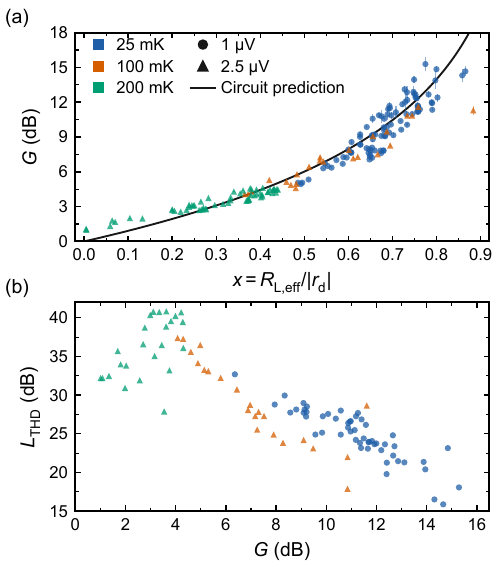}
\caption{Voltage gain and waveform distortion in Device A.
(a) Current-derived gain $G$ versus normalized loading $x=R_{L,\mathrm{eff}}/|r_d|$. Vertical bars show the standard error of the ten single-cycle gains. The solid line gives the differential circuit prediction $G_{\mathrm{diff}}=-20\log_{10}(1-x)$.
(b) Linearity $L_{\mathrm{THD}}$ versus gain, for measurements whose harmonics are resolved above the noise. Larger $L_{\mathrm{THD}}$ indicates less harmonic distortion. Blue, orange, and green indicate $25$, $100$, and $200\,\mathrm{mK}$. Circles and triangles indicate $1$ and $2.5\,\mu\mathrm{V}$ nominal peak input, respectively.}
\label{fig:gain-distortion}
\end{figure}

Across the measurements in Fig.~\ref{fig:gain-distortion}(a), which span three bath temperatures and a range of loads, operating points, and input amplitudes, the measured finite-amplitude gain increases as the normalized load $x = R_{L,\mathrm{eff}}/|r_d|$ approaches unity, in general agreement with the differential prediction of Eq.~\ref{eq:results-circuit-gain}. This consistency indicates that the local differential resistance provides a useful description of the amplification response, despite variations in the underlying thermoelectric characteristics.

To quantify waveform distortion, we define the linearity metric $L_{\mathrm{THD}}$ from the amplitudes of the second through fifth output harmonics~\cite{trupiano2026zero}:
\begin{equation}
L_{\mathrm{THD}}=-20\log_{10}\left(
\frac{\sqrt{\sum_{n=2}^{5}A_n^2}}{A_1}\right),
\label{eq:results-linearity}
\end{equation}
where $A_n$ is the amplitude of the $n$th harmonic of the reconstructed output. Larger $L_{\mathrm{THD}}$ means less distortion. When the distortion is small, the harmonics become comparable to the measurement noise, so Fig.~\ref{fig:gain-distortion}(b) includes only measurements in which the summed power of harmonics two to five is at least five times the noise estimated from the spectrum between the harmonics. Within the $25$ and $100\,\mathrm{mK}$ series, $L_{\mathrm{THD}}$ generally decreases as the gain increases. Larger amplified signals explore a wider portion of the nonlinear current--voltage characteristic. The variations in differential resistance then distort the waveform, producing the asymmetry observed at $14\,\mathrm{k}\Omega$ in Fig.~\ref{fig:amplification}. The gain--linearity relationship therefore identifies the extent and uniformity of the NDR branch as constraints on usable amplification. Engineering a wider region with more uniform negative differential resistance could improve the gain attainable at a given linearity.

A second device (Device B), fabricated with the same nominal design as Device A, also exhibits increasing gain with normalized loading at $25\,\mathrm{mK}$. The corresponding gain measurements and representative amplified waveforms are shown in Figs.~\ref{fig:deviceB-gain} and \ref{fig:deviceB-waveforms} of Appendix~\ref{sec:deviceB}, respectively.

Operation at 25~mK, low local heating power, and compatibility with established superconducting fabrication techniques make this approach particularly attractive for integrating voltage amplification directly at the mixing chamber. The estimated hot-electrode heating power of $68\,\mathrm{pW}$ does not represent the total amplifier power consumption or the thermal budget of an integrated device. In these experiments, both the external load and the heater-bias series resistor were at room temperature. Integration at the mixing chamber would require thermal anchoring and a heat budget that includes dissipation in the local load and heater-bias circuitry.

Regarding the dynamical response, the theoretical model does not require modulating the thermal imbalance at the electrical signal frequency. For fixed electrode occupations, it predicts an RC-limited cutoff of order $100\,\mathrm{MHz}$ for representative circuit parameters~\cite{trupiano2026zero}. The present measurements establish quasi-static amplification, and the electrical bandwidth and input-referred noise remain to be measured.

\section{Conclusions}

Quasi-static voltage amplification was demonstrated at a bath temperature of 25 mK using thermally driven quasiparticle transport in an asymmetric superconducting tunnel junction. Under suitable loading conditions, negative differential resistance yielded a voltage gain exceeding 10 dB. The observed relationship between gain and linearity indicates that the extent and uniformity of the active region limit the usable gain. Amplification was also observed at bath temperatures of up to $200\,\mathrm{mK}$. The observation of load-dependent gain in a second device provides further evidence for the proposed circuit mechanism.

These results demonstrate that bipolar superconducting thermoelectricity can support signal amplification in addition to electrical power generation. At the selected operating point, the junction simultaneously delivers DC electrical power and amplifies an applied voltage signal. The demonstration of direct voltage-to-voltage amplification at 25~mK, combined with low local heating power and compatibility with established superconducting fabrication techniques, suggests that this approach could enable signal amplification directly at the mixing chamber.

\bibliographystyle{achemso}
\bibliography{references}

\clearpage
\onecolumngrid
\appendix
\section*{Appendices: Supporting Information}

\section{Experimental Methods}
\label{sec:platform}
Device A and Device B are asymmetric Al/AlO$_x$/Cu--Al tunnel junctions. The Al electrode has the larger superconducting gap $\Delta_2$, and the Cu/Al bilayer has the smaller gap $\Delta_1$, with $\Delta_2>\Delta_1$. Two auxiliary tunnel junctions heat the Al electrode independently of the electrical input.

\subsection{Fabrication}
\label{sec:fabrication}
The devices were fabricated on Si substrates covered with $300\,\mathrm{nm}$ thermally grown SiO$_2$, using two maskless laser-lithography steps (Raith picoMaster). A LOR~20B/S1805 resist bilayer was patterned into a suspended mask defining the tunnel junctions and heaters in a single run of two-angle electron-beam shadow evaporation, at a base pressure of $10^{-9}\,\mathrm{mbar}$ and a deposition rate of $1\,\text{\AA}/\mathrm{s}$. A $20\,\mathrm{nm}$ Al film was deposited at $+48^\circ$, forming the hot electrode with the larger gap, $\Delta_2$. In-situ oxidation for $45\,\mathrm{min}$ in $10\,\mathrm{mbar}$ O$_2$ formed the AlO$_x$ tunnel barriers. The cold Cu($11\,\mathrm{nm}$)/Al($29\,\mathrm{nm}$) bilayer, with the smaller gap $\Delta_1<\Delta_2$, was then deposited at $-48^\circ$, with Cu facing the barrier.

A final in-situ oxidation for $10\,\mathrm{min}$ in $5\,\mathrm{mbar}$ O$_2$ passivated the exposed Al surfaces before air exposure. After subsequent ambient processing, this oxide forms the tunnel barrier between the bilayer and the quasiparticle traps. Following lift-off, a second lithographic step using AZ1515 resist, aligned with the first pattern, defined the traps. AZ Developer was used to avoid etching the Al films. The traps consisted of $500\,\mathrm{nm}$ Cu deposited by sputtering.

The approximate junction overlap dimensions, estimated from SEM images, are $15.4\times3.4\,\mu\mathrm{m}^2$ for Device A and $15.2\times3.7\,\mu\mathrm{m}^2$ for Device B, corresponding to areas of approximately $50$ and $55\,\mu\mathrm{m}^2$, respectively. The normal-state tunnel resistances, estimated from the high-current resistive branches at $100\,\mathrm{mK}$, are approximately $57$ and $68\,\Omega$, yielding specific tunnel resistances of $2.9\times10^3$ and $3.7\times10^3\,\Omega\,\mu\mathrm{m}^2$, respectively.

\subsection{Cryogenic and electrical setup}
\label{sec:setup}
We performed the measurements with an Oxford Instruments Triton 200 dilution refrigerator, primarily at a bath temperature of $25\,\mathrm{mK}$, with additional Device A amplification measurements at $100$ and $200\,\mathrm{mK}$. A superconducting magnet supplied a nominally in-plane magnetic field to control the Josephson contribution.

A programmable Yokogawa source drove the junction and an adjustable room-temperature load through a $10^{-5}$ voltage divider. We acquired current and junction voltage with transimpedance and voltage amplifiers and digital voltmeters; we filtered the junction-voltage line over DC--$3\,\mathrm{Hz}$. The DC characteristics were measured by sweeping the source voltage at fixed heater drive.

\subsection{Thermal driving}
\label{sec:heater-method}
\begin{figure}[!htbp]
\centering
\includegraphics[width=0.93\linewidth]{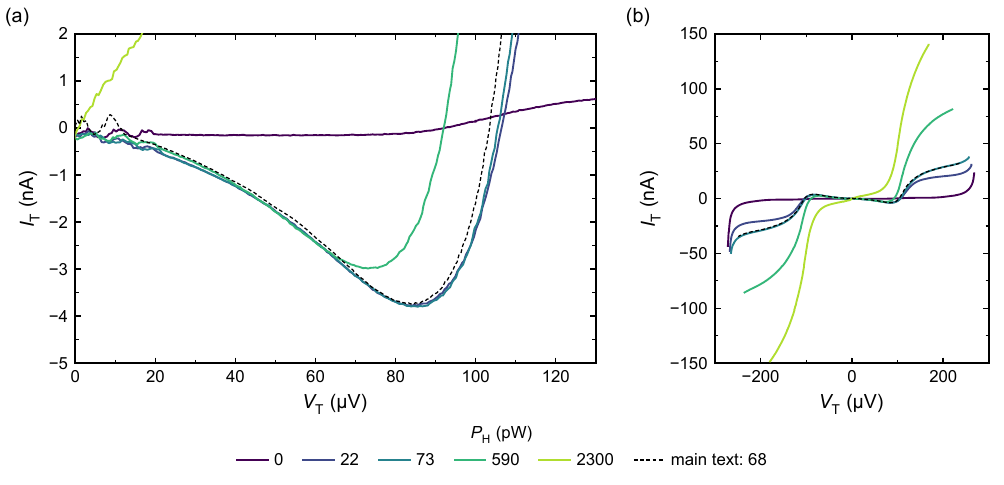}
\caption{Heater dependence of Device A transport at $25\,\mathrm{mK}$: (a) active region and (b) wider voltage range. Legend values are estimated powers $P_H$ delivered to the Al electrode [Eq.~\ref{eq:heater}]. The dashed curve is the characteristic shown in Fig.~\ref{fig:device}(c).}
\label{fig:heater-dependence}
\end{figure}

The two heater junctions are connected in series and biased through a room-temperature $1\,\mathrm{M}\Omega$ resistor. Their current $I_H$ and combined voltage $V_H$ give
\begin{equation}
 P_{\mathrm{tot}}=I_HV_H,\qquad
 P_H=\tfrac12 P_{\mathrm{tot}}.
 \label{eq:heater}
\end{equation}
Here, $P_H$ estimates the power delivered to the Al electrode, assuming an equal power partition between the electrodes of each heater. Electrode electronic temperatures were not measured directly. Above about $60\,\mathrm{nA}$, the combined characteristic of the two heaters of Device A, measured at $100\,\mathrm{mK}$, is linear, with a differential resistance of approximately $7.2\,\mathrm{k}\Omega$ and a zero-current intercept of approximately $0.19\,\mathrm{mV}$. This resistance is negligible compared to $R_s$, so the bias fixes $I_H\simeq V_B/R_s$. The heater characteristic enters only through $V_H$ and thus the estimate of $P_H$. Its precise form is not critical because the thermoelectric response changes little between 22 and $73\,\mathrm{pW}$ (Fig.~\ref{fig:heater-dependence}).

Figure~\ref{fig:heater-dependence} shows how the characteristic depends on heating: moderate thermal driving gives a pronounced thermoelectric response, while stronger heating weakens the negative-current branch and reduces the voltage range suitable for amplification.

\subsection{Voltage reconstruction and gain}
\label{sec:gain}
The source alternated modulated and adjacent unmodulated reference points in a stepped quasi-static acquisition. The measured current difference is
\[
 \delta I_T=I_T^{\mathrm{mod}}-I_T^{\mathrm{ref}},
\]
where the superscripts denote modulated and reference measurements. The circuit law gives
\begin{equation}
 \begin{aligned}
 V_T&=V_{\mathrm{in}}-R_{L,\mathrm{eff}}I_T,\\
 \delta V_T=V_T-V_q
 &=\delta V_{\mathrm{in}}-R_{L,\mathrm{eff}}\delta I_T,
 \end{aligned}
 \label{eq:reconstruction}
\end{equation}
with $R_{L,\mathrm{eff}}=R_L+R_{\mathrm{series}}$, $R_{\mathrm{series}}=0.70\,\mathrm{k}\Omega$ for both devices and the quiescent junction voltage $V_q$. The programmed input is $\delta V_{\mathrm{in}}=V_0\sin\varphi$, with the peak amplitude $V_0$ after the divider.

The differential voltage gain and its decibel representation are
\begin{equation}
 g_V=\frac{\mathrm{d}V_T}{\mathrm{d}V_{\mathrm{in}}},\qquad
 G=20\log_{10}|g_V|.
 \label{eq:gain-estimator}
\end{equation}

For finite-amplitude measurements, the voltage gain is obtained by linearly fitting the reconstructed junction-voltage change versus the applied input modulation. The waveforms displayed are averages over ten cycles. The differential resistance $r_d$ is the inverse of the local slope of an independently measured DC characteristic at the operating voltage, obtained by local cubic smoothing.

For an NDR operating point, the local circuit gain is~\cite{trupiano2026zero}
\begin{align}
g_{V,\mathrm{diff}}&=\frac{1}{1-x},\\
G_{\mathrm{diff}}&=-20\log_{10}(1-x),
\label{eq:circuit-gain}\\
x&=\frac{R_{L,\mathrm{eff}}}{|r_d|},\quad 0<x<1.
\label{eq:circuit}
\end{align}
This domain gives a positive local restoring conductance in the resistive source circuit. The finite-amplitude gain can differ from this differential prediction because the output spans a nonlinear portion of the current--voltage characteristic.

\section{Equilibrium spectra and superconducting gaps}
\label{sec:spectra}
The unheated characteristics of Device A, measured at bath temperatures of approximately $25$ to $700\,\mathrm{mK}$, reveal the two superconducting energy scales. See representative traces in Fig.~\ref{fig:spectroscopy}(a). At low temperature, the current increases sharply at the sum-gap threshold $e|V_T|\simeq\Delta_1+\Delta_2$. Here, occupied states at the negative gap edge of one electrode align with unoccupied states at the positive gap edge of the other. Energies are measured from the chemical potentials of the respective electrodes. The matching peak at $e|V_T|\simeq|\Delta_2-\Delta_1|$ arises when the gap edges on the same side of the chemical potentials align. Quasiparticles occupying states at these gap edges then tunnel between the two density-of-states peaks, and the peak current increases with temperature as more of these states become occupied. The shifting feature positions track the temperature dependence of the gaps.

The quasiparticle tunneling current underlying these spectral features is~\cite{marchegiani2020nonlinear, trupiano2026zero}
\begin{equation}
I_T = \frac{1}{eR_T}\int_{-\infty}^{\infty}
dE\,N_1(E,T_1)N_2(E-eV_T,T_2)\left[f(E-eV_T,T_2)-f(E,T_1)\right].
\label{eq:tunnel-current}
\end{equation}
where $e>0$, $R_T$ is the normal-state tunnel resistance, $N_i$ is the normalized quasiparticle density of states, and $f$ is the Fermi function. The unheated spectra have $T_1=T_2\simeq T_B$. Heating the Al electrode changes the relative occupations and can reverse the current at finite voltage. Equilibrium matching and thermoelectric transport therefore involve the same spectral structure under different occupation conditions.

The steepest rises in the tunneling characteristics identify the sum-edge and matching-peak voltages, $V_{\Sigma}$ and $V_{\mathrm{m}}$, combining both voltage polarities [inset of Fig.~\ref{fig:spectroscopy}(a)]. Where both features are resolved, the gaps follow from
\begin{equation}
 \frac{\Delta_1}{e}=\frac{V_{\Sigma}-V_{\mathrm{m}}}{2},\qquad
 \frac{\Delta_2}{e}=\frac{V_{\Sigma}+V_{\mathrm{m}}}{2}.
 \label{eq:gaps}
\end{equation}
The resulting gap values are correlated reconstructions of the same spectral features [Fig.~\ref{fig:spectroscopy}(b)], rather than separate direct measurements of each electrode gap.

The temperature dependence of the superconducting gap is obtained from the self-consistent BCS gap equation~\cite{tinkham1996introduction}
\begin{equation}
1=\lambda\int_0^{\hbar\omega_D}\frac{\tanh(E_\xi/2k_BT)}{E_\xi}\,\mathrm{d}\xi,
\label{eq:bcs-gap}
\end{equation}
where $E_\xi=\sqrt{\xi^2+\Delta^2(T)}$, $\xi$ is the normal-state single-particle energy measured from the chemical potential, $\lambda$ is the dimensionless pairing interaction, and $\omega_D$ is the Debye frequency. In the weak-coupling limit, the normalized gap $b(t)=\Delta(T)/\Delta(0)$ is a universal function of the reduced temperature $t=T/T_c$, obtained by numerically solving the gap equation. The Al fit uses $\Delta_2(T)=\Delta_2(0)b(T/T_{c,2})$, with $T_{c,2}=\Delta_2(0)/(1.764k_B)$. For the Cu/Al bilayer, whose superconducting gap is modified by the proximity effect, we adopt the same BCS temperature dependence as an empirical description, treating $\Delta_1(0)$ and $T_{c,1}$ as independent fitting parameters. The fits yield $\Delta_1(0)\simeq87.4\,\mu\mathrm{eV}$, $\Delta_2(0)\simeq185.0\,\mu\mathrm{eV}$, $T_{c,1}\simeq0.665\,\mathrm{K}$ and $T_{c,2}\simeq1.22\,\mathrm{K}$. The unequal gap scales establish the spectral asymmetry relevant to nonlinear thermoelectric amplification.

\section{Additional amplification measurements}
\label{sec:deviceB}

\begin{figure}[!htbp]
\centering
\includegraphics[width=0.47\linewidth]{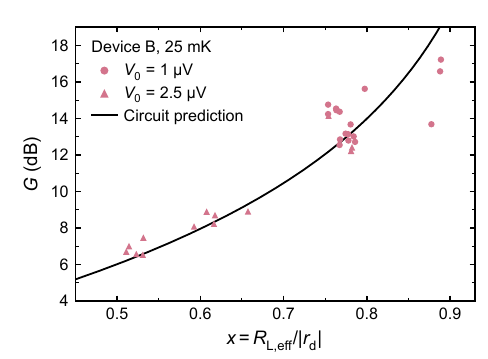}
\caption{Device B voltage gain versus normalized loading $x=R_{L,\mathrm{eff}}/|r_d|$ at $25\,\mathrm{mK}$. Circles and triangles denote nominal peak input amplitudes $V_0=1$ and $2.5\,\mu\mathrm{V}$, respectively. The black curve shows the circuit prediction of Eq.~\ref{eq:circuit-gain}.}
\label{fig:deviceB-gain}
\end{figure}

\begin{figure}[!htbp]
\centering
\includegraphics[width=0.75\linewidth]{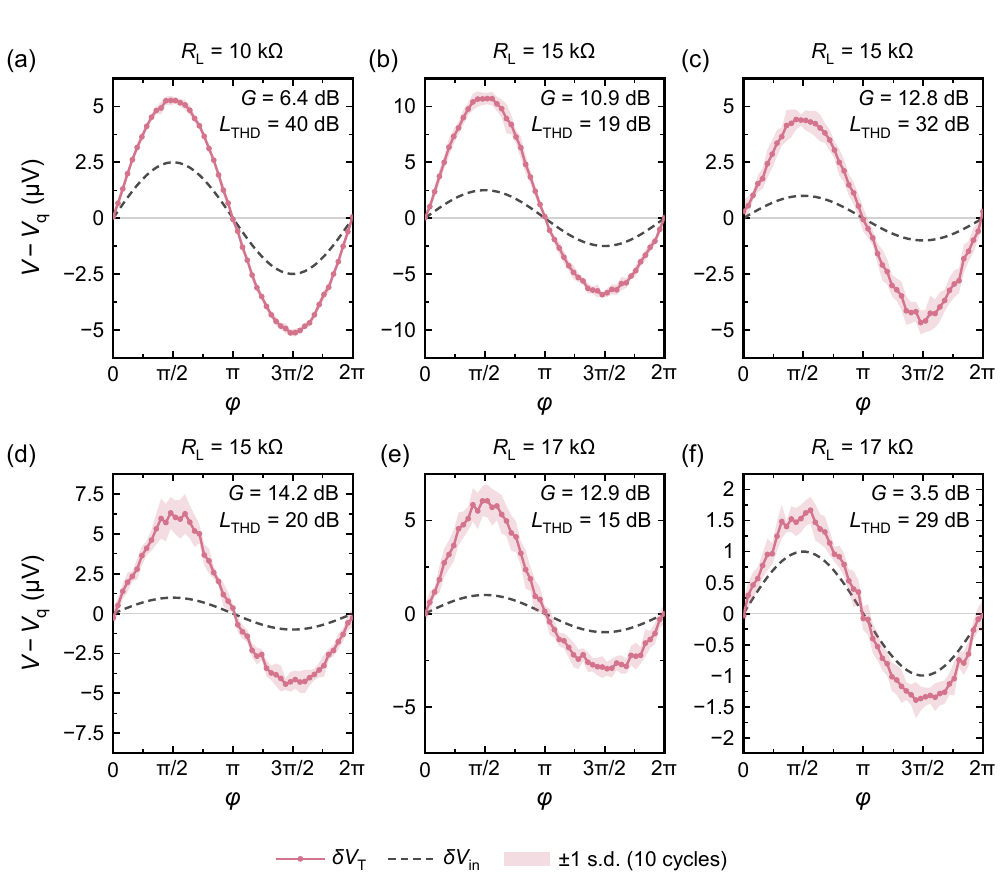}
\caption{Representative Device B voltage waveforms at $25\,\mathrm{mK}$ for the loads shown. Colored curves are reconstructed junction-voltage changes $V_T-V_q$, dashed curves are the input $\delta V_{\mathrm{in}}$, and shading indicates one standard deviation over ten cycles. The horizontal axis $\phi$ represents the phase of the sinusoidal input. Input peaks are $2.5\,\mu\mathrm{V}$ in (a,b) and $1\,\mu\mathrm{V}$ in (c)--(f). Panels report voltage gain $G$ and the linearity metric $L_{\mathrm{THD}}$. Larger values of the latter indicate lower harmonic distortion.}
\label{fig:deviceB-waveforms}
\end{figure}

Figures~\ref{fig:deviceB-gain} and \ref{fig:deviceB-waveforms} demonstrate voltage amplification in a second junction. The gain increases as the effective load approaches the magnitude of the negative differential resistance, as expected from Eq.~\ref{eq:circuit-gain}.

\end{document}